%% file: main.tex
\documentclass[aip,apl,reprint,amsmath,amssymb]{revtex4-2}
\usepackage{graphicx}
\usepackage{booktabs}
\usepackage[colorlinks=true,allcolors=blue]{hyperref}

\begin{document}

\title{A magnetic moment standard based on lengths}

\author{D. Pescia}
\email{pescia@solid.phys.ethz.ch}
\author{N. Saratz}
\altaffiliation{Current address: Sensirion AG, 
8712 Staefa, Switzerland}
\author{U. Ramsperger}
\altaffiliation{Current address: Labor fuer Ionenstrahlphysik (LIP),
ETH Zurich, 8093 Zurich,
Switzerland}
\affiliation{Laboratory for Solid State Physics, ETH Zurich, 8093 Zurich,
Switzerland}

\begin{abstract}
For a perpendicularly magnetized ultrathin film of area $A$ with stripe
domains of width $L$, the magnetic moment per unit applied field at zero
field is $\partial\mathcal M/\partial H=\frac4\pi AL$. This law contains no
explicit material constant---neither the domain magnetization, nor the magnetic
anisotropy, nor the wall energy---only lengths, and its prefactor holds for
walls of any profile, in the regime $d\ll t\ll L$, with $d$ the film
thickness and $t$ the wall width, the corrections being of relative order
$(t/L)^2$ and $(d/L)^2$. We propose such films as magnetic moment and
susceptibility standards, traceable to lengths rather than to mechanical
forces.
\end{abstract}

\maketitle

Magnetometers are calibrated with reference samples. For the magnetic
moment, the U.S. National Institute of Standards and Technology issues
ferromagnetic spheres of certified saturation moment;\cite{SRM772a,SRM2853}
for the susceptibility, a platinum cylinder (SRM 764a) of certified mass
susceptibility.\cite{SRM764a} The development of a thin-film standard is
described in Ref.~\onlinecite{Pappas}.
In all cases the magnetic moment is measured with,\cite{SRM772a,SRM2853,SRM764a}
or calibrated with respect to,\cite{Pappas} the Faraday method, which
determines the mechanical force exerted on the sample by an inhomogeneous
magnetic field.

Curiously, the unit of a magnetic moment (A\,m$^2$) divided by the unit of
the magnetic field $H$ (A/m) is just a volume (m$^3$). This suggests that the
ratio of these two quantities might be traceable to the product of lengths.
This Letter proposes a standard whose value is indeed fixed by lengths alone.
Experimental results on ultrathin Fe films on Cu(001) support the proposal.

\begin{figure}[hbt!]
\includegraphics[width=\columnwidth]{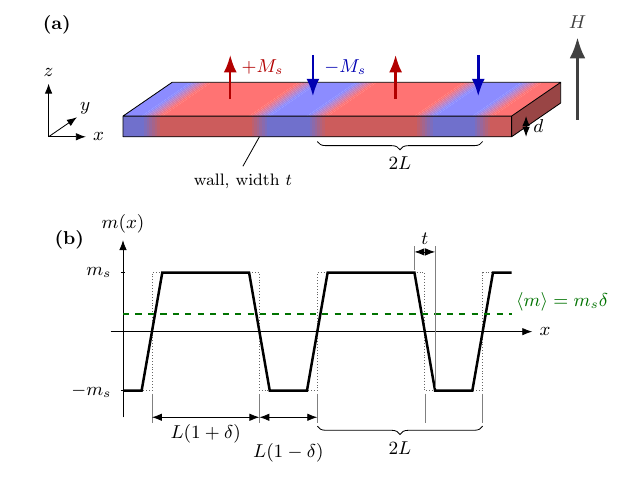}
\caption{Stripe domains in a film of thickness $d$ in a field $H$ along
the normal $z$. (a) Domains magnetized along $+z$ (red, $+M_s$) and $-z$ (blue, $-M_s$),
separated by walls of width $t$; period $2L$; thickness exaggerated.
(b) Profile $m(x)$ of the $z$ magnetization, in units of
$M_0\doteq g\mu_BS/a^3$ ($a$ the lattice constant, $S$ the spin number).
The field widens the majority stripes to $L(1+\delta)$ and narrows the
minority ones to $L(1-\delta)$, so that $\langle m\rangle=m_s\delta$
(dashed). Solid: the sharp profile (dotted) convolved with the box kernel.
$\delta=0.3$, $t=L/4$.}
\label{fig:stripes}
\end{figure}

Ultrathin films with perpendicular magnetization do not sustain a uniform
magnetization: the dipolar interaction breaks them into stripe domains of
width $L$, i.e., with period
$2L$\cite{Yafet,Kashuba,Garel,Giuliani} (Fig.~\ref{fig:stripes}). At zero applied magnetic field the domains magnetized along $+z$ and those magnetized along $-z$ have exactly the same width. A small field $H$ along the film normal $z$ displaces
the walls and produces a nonvanishing average magnetization $M$
(Fig.~\ref{fig:stripes}). The central
result of this Letter concerns the initial susceptibility
$\chi\doteq\partial M/\partial H|_{H=0}$ and can be cast into one simple
equation. Let $d$ be the thickness of the film and $t$ the width of the
walls (Fig.~\ref{fig:stripes}). Then, in the regime $d\ll t\ll L$,
\begin{equation}
\chi=\frac4\pi\,\frac Ld\Big[1+O\Big(\frac{t^2}{L^2}\Big)+O\Big(\frac{d^2}{L^2}\Big)\Big],
\label{eq:law}
\end{equation}
independent of the domain magnetization, the wall energy, the wall profile
and the temperature, which enters only through $L(T)$. In ultrathin Fe films on
Cu(001)\cite{SaratzPRB,SaratzNC} $L/d$, and hence $\chi$, takes values of
order $10^2$--$10^5$ (Table~\ref{tab:values}), to be compared with the susceptibility $\simeq2.7\times10^{-4}$ of the NIST Pt standard.\cite{SRM764a} For a film of area $A$, with the moment $\mathcal M\doteq MAd$, Eq.~(\ref{eq:law}) reads, up to
the small corrections,
\begin{equation}
\frac{\partial\mathcal M}{\partial H}\Big|_{H=0}=\frac4\pi\,A\,L ,
\label{eq:standard}
\end{equation}
i.e., a moment per unit field fixed by two lengths. The law, Eq.~(\ref{eq:law}), was
derived previously.\cite{SaratzNC,PRA} In that context, however, the corrections due to the finite wall width and to the thickness beyond the ultrathin limit did not appear explicitly. The idea of relating a magnetic quantity solely to lengths is new to this Letter. We also provide experimental data on ultrathin Fe films on Cu(001) that complement those of Ref.~\onlinecite{SaratzNC}, and we extend Eq.~(\ref{eq:law}) beyond the linear range. Finally, a practical situation in which the displacement of a wall amplifies a magnetic field locally is also described.

The first step of the quantitative derivation of Eq.~(\ref{eq:law}) is  establishing a computable but realistic model. We use a slab of thickness $d$ hosting a continuous magnetization distribution. The magnetization is assumed to be uniform across the
thickness, which is justified as long as $d$ is much smaller than the width
of a domain wall, so that a profile along the normal has no room to
develop. The model further retains only the
$z$ component of the magnetization vector: inside the walls separating domains of
opposite magnetization, in-plane components of $\vec M$ appear, but the wall is
represented only by the $z$ component changing sign across the width $t$ [Fig.~\ref{fig:stripes}(a)]. We further assume, referring to Fig.~\ref{fig:stripes}(b), profiles of the magnetization that are periodic along the $x$ direction, with period $2L$:
$m(x)=a_0+\sum_{n\ge1}a_n\cos k_nx$, $k_n\doteq nk$, with $k\doteq\frac\pi L$ ($m$ in units of $M_0$, see Fig.~\ref{fig:stripes}). The coefficients $a_n$ are fixed by the following mild assumptions. The fundamental profile consists of minority stripes of width $L(1-\delta)$ and majority stripes of width $L(1+\delta)$, carrying the values $-m_s$ and $+m_s$, $m_s\le1$, and separated by infinitely sharp walls [Fig.~\ref{fig:stripes}(b), dotted]. We explicitly introduce the
number $m_s$, which measures the domain
magnetization $M_0m_s$, reduced at finite temperature below its
ground-state value $M_0$. In the end, we will see that $m_s$ cancels out. A further degree of freedom is introduced by convolving the sharp profile with an even, normalized kernel $K_t(x)$ of characteristic width
$t$ (SM, Sec.~\ref{SM-sec:Fourier}). The convolution spreads the sharp walls
into walls of finite width---a simple example is the box kernel,
$K_t(x)=1/t$ for $|x|<t/2$ and zero elsewhere, which produces a ``ramp''
profile, with straight lines connecting the domains of opposite sign [Fig.~\ref{fig:stripes}(b), solid]. The exact shape of $K_t$ will turn out to be irrelevant for the law, Eq.~(\ref{eq:law}): it enters only the correction of order $(t/L)^2$ [Eq.~(\ref{eq:result})]. What the calculation needs is its Fourier transform, the form factor of the walls $g_n\doteq\int dx\,K_t(x)\cos k_nx$: since a convolution in
real space is a product in Fourier space, the coefficients $a_n$ are the
products of the coefficients of the sharp profile---known exactly as a function of $\delta$ [SM, Eq.~(\ref{SM-eq:sharp})]---and $g_n$. For expressing the final result, we also need the property that $g_n$ depends on $n$ and $t$ only through $\varepsilon n$, with $\varepsilon\doteq kt=\pi t/L$ [SM, Eq.~(\ref{SM-eq:formfactor})].

The second step is establishing the variational problem that must be solved. The application of a magnetic field $H$ along the $z$-direction produces a wall displacement $L\delta$, i.e. a magnetization $M\doteq M_0m_s\delta$. Its Zeeman energy (per unit area) $-\mu_0dMH$ is negative, i.e. the magnetic field drives the wall displacement. The magnetostatic energy per unit area, ${\cal E}_M=\text{const}+\frac{\mu_0}2\,d\,\chi^{-1}M^2+\dots$ [SM, Sec.~\ref{SM-sec:slab} and Refs.~\onlinecite{Garel,Saratz,SaratzPRB}], has a positive $M^2$ term and thus opposes the displacement. (As the field-driven displacement only translates the walls as a whole,
without changing their number or their profile, their internal structure
and their energy do not contribute to the $M^2$ term.) The energy
$\frac{\mu_0}2\,d\,\chi^{-1}M^2-\mu_0dHM$ is minimal at $M=\chi H$, which identifies the coefficient of the $M^2$ term of ${\cal E}_M$---the ``stiffness'' against displacement---with the inverse of the sought-for
susceptibility [SM, Eq.~(\ref{SM-eq:stif})].

We can now formulate the main result of this paper. In the ultrathin limit (small $kd$) one finds [SM, Sec.~\ref{SM-sec:thin}]
\begin{equation}
\chi^{-1}=\Big[1+2\sum_{n\ge1}(-1)^nF(\varepsilon n)\Big]
-k\,d\,\sum_{n\ge1}(-1)^nn\,F(\varepsilon n)+\dots
\label{eq:thin}
\end{equation}
with $F(\varepsilon n)\doteq g_n^2$, $F$ even and $F(0)=1$ [SM, Eq.~(\ref{SM-eq:formfactor})].
The proof of Eq.~(\ref{eq:thin}) relies on the following 

\noindent\textbf{Lemma} (sum rule for the form factor). If the kernel, whatever its shape,
vanishes for $|x|>t/2$ and the walls do not overlap, $t\le L$,
\begin{equation}
1+2\sum_{n\ge1}(-1)^nF(\varepsilon n)=0
\label{eq:sumrule}
\end{equation}
\textit{Proof.} By Parseval's theorem, the
average over a period of $m^2$ is $\langle m^2\rangle=a_0^2+\frac12\sum_{n\ge1}a_n^2$. 
Expanding the right-hand side for small $\delta$, one finds that the $\delta^2$ component of $\langle m^2\rangle$ amounts to
\begin{equation}
\langle m^2\rangle\big|_{\delta^2}
=m_s^2\delta^2\Big[1+2\sum_{n\ge1}(-1)^nF(\varepsilon n)\Big].
\end{equation}
In real space, on the other hand, since $K_t$ vanishes for $|x|>t/2$, the
profile differs from $\pm m_s$ only within a distance $t/2$ of each sharp
wall, where it is a rigidly shifted copy of the same wall profile. As long
as these intervals do not overlap, each wall (a period contains two walls)
reduces the integral of $m^2$ by the same amount, independent of its
position. Hence $\langle m^2\rangle$ does not depend on $\delta$, and the
coefficient of $\delta^2$ must vanish, which is the sum rule.\quad$\square$\\
A second proof, with Boole's summation formula, shows that the sum rule
holds to all orders in $t/L$ for any kernel. For walls with exponential
tails, such as $\tanh(x/t)$, the walls always overlap slightly, and the sum
rule is violated by terms of order $e^{-2L/t}$, i.e.\ beyond all orders
(SM, Sec.~\ref{SM-sec:sumrule2}).\\
The sum rule requires some explaining. The ``1'' in the square bracket originates from $a_0^2=m_s^2\delta^2$, i.e. from the uniform component created
by the wall displacement: it is the magnetostatic energy
$\frac12\mu_0M^2$ of a film magnetized uniformly along its normal and, by itself, would give $\chi=1$. In other words: it is the self-energy (per unit area) of a uniform magnetization $+M$ in its demagnetizing field $-M$. The sum $2\sum_{n\ge1}(-1)^nF(\varepsilon n)$ originates from the harmonics,
the modulated magnetization of the stripes, whose amplitudes change with
$\delta$: the odd harmonics, which carry the symmetric pattern at
$\delta=0$, lose weight, while the even ones, absent at $\delta=0$, grow. The modulated magnetization's own energy changes with $\delta$, and its net change is negative: it compensates exactly the positive contribution $\frac12\mu_0dM^2$.\\
What follows the square bracket in Eq.~(\ref{eq:thin}) is a tiny correction of order $kd$, which describes the stray field of
the stripes leaving the film and closing over distances of order $L$, a
non-local effect absent for a uniform magnetization. Because of the sum rule, this tiny correction provides the only stiffness opposing the wall displacement, so that $1/\chi$ is of order $d/L$ and $\chi$ of order $L/d$. A precise evaluation of this tiny correction and of the next ones, of order $(kd)^2$ and $(kd)^3$, with the Abel and Boole summation formulas [SM, Secs.~\ref{SM-sec:AbelBoole}, \ref{SM-sec:thin} and \ref{SM-sec:beyond}] gives
\begin{equation}
\chi=\frac{4}{\pi}\,\frac{L}{d}\Big[1+\frac{\varepsilon^2}{4}F''(0)
+\frac{\pi^2}{24}\,\frac{d^2}{L^2}+\dots\Big].
\label{eq:result}
\end{equation}
The wall structure enters only at order $(t/L)^2$: for the
box kernel the correction is $-\pi^2t^2/(24L^2)$, for a Bloch wall with the
profile $\tanh(x/t)$ ($t$ the decay length of the profile) it is $-\pi^4t^2/(24L^2)$. The thickness enters only
at order $(d/L)^2$; for sharp walls the susceptibility is known exactly
for any thickness [SM, Eq.~(\ref{SM-eq:chisharp})] and reproduces this
correction. Equation~(\ref{eq:result}) concludes the derivation of
Eq.~(\ref{eq:law}).

\begin{figure}[hbt!]
\includegraphics[width=\columnwidth]{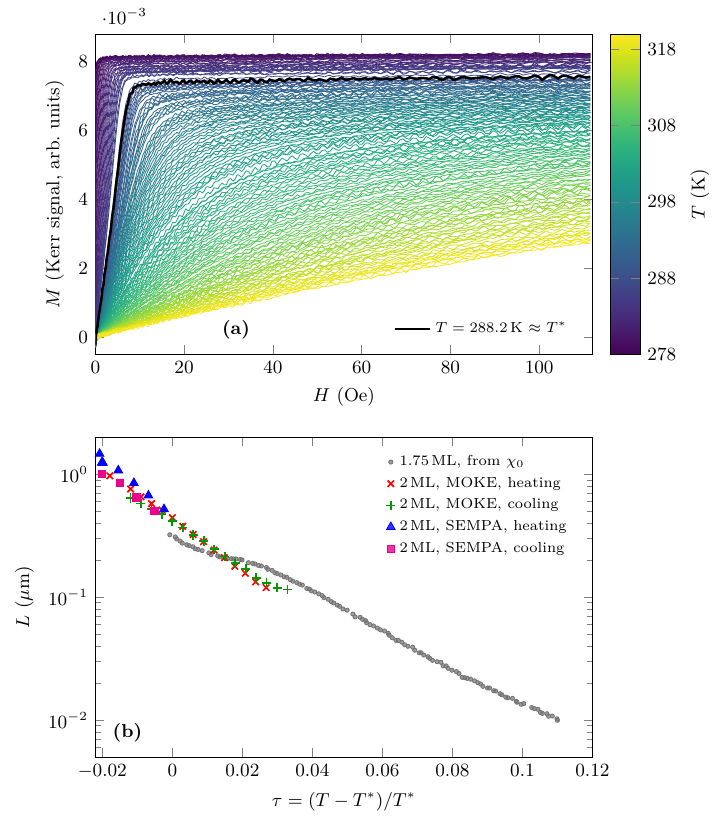}
\caption{(a) Magnetization curves $M(H)$ of a 1.75\,ML Fe film on Cu(001),
measured by MOKE (Kerr signal, arbitrary units) at 153 temperatures between
$278$\,K and $320$\,K (color scale). Black: $T=288.2$\,K, close to
$T^*=288$\,K. (b) Stripe width obtained with Eq.~(\ref{eq:law}) from the
initial susceptibility $\chi_0$ of each curve in (a) with $T\ge T^*$, versus
$\tau=(T-T^*)/T^*$ (fit and calibration: SM, Sec.~\ref{SM-sec:fit}).
Colored symbols: stripe width of a 2\,ML film from
Ref.~\onlinecite{SaratzNC} (Fig.~6g), from the susceptibility measured by
MOKE (crosses) and from SEMPA images (triangles, squares), in heating and
cooling.}
\label{fig:MH}
\end{figure}

We now report experimental results that support Eq.~(\ref{eq:law}). Fe
films of a few atomic layers on Cu(001) are perpendicularly magnetized and
form stripe domains whose width changes with temperature by orders of
magnitude.\cite{SaratzPRB,SaratzNC} Figure~\ref{fig:MH}(a) shows a set of
$M(H)$ curves of a 1.75\,ML film, measured with the magneto-optical Kerr
effect (MOKE) in a range of temperatures where a linear low-field behavior
is clearly identified. The stripe width obtained through
Eq.~(\ref{eq:law}) from the initial slope of these curves, with the Kerr
signal converted into magnetization by the signal of the saturated film, is
plotted in gray in Fig.~\ref{fig:MH}(b). The crosses are the widths
obtained in the same way for a 2\,ML film.\cite{SaratzNC} Below a
temperature $T^*$ the stripes do not move and can be imaged by scanning
electron microscopy with polarization analysis (SEMPA).\cite{SaratzNC}
Although the domain magnetization is reduced with respect to its
low-temperature value,\cite{SaratzNC} the stripes have a clearly
identifiable rectangular profile [Figs.~6(a)--6(f) of
Ref.~\onlinecite{SaratzNC}]. The widths determined from the images are also
shown in Fig.~\ref{fig:MH}(b) (triangles and squares). Below $T^*$, where
both are available, the width obtained from $\chi$ coincides with the imaged
width within the experimental uncertainty. The law is thus realized in a
real material at finite temperature, and a measurement of $\chi$ is a
measurement of $L$.

\begin{figure}[hbt!]
\includegraphics[width=\columnwidth]{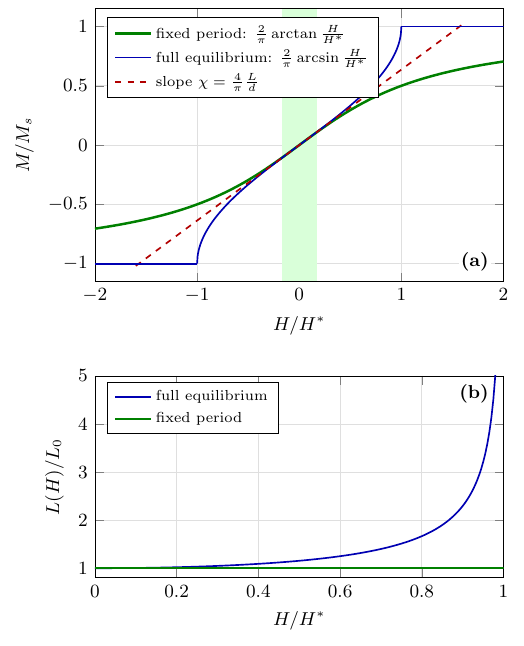}
\caption{(a) Magnetization curve of sharp-walled stripes at fixed period,
Eq.~(\ref{eq:arctan}), and in full equilibrium with an adjusting period,
Eq.~(\ref{eq:arcsin}), saturated at $H=H^*(L_0)$; both have the initial
slope of Eq.~(\ref{eq:law}) (dashed). Shaded: $1\%$ linear range. (b) The
period in full equilibrium and at fixed period.}
\label{fig:mH}
\end{figure}

Beyond the linear range at low fields, the curves in Fig.~\ref{fig:MH}(a)
display a non-linear approach to saturation. To describe this regime, one needs the magnetostatic energy beyond small $\delta$. The magnetostatic energy per unit area ${\cal E}_M(L,\delta)$ is known exactly for sharp walls in the ultrathin limit of the present model [SM, Sec.~\ref{SM-sec:anydelta}, Eq.~(\ref{SM-eq:Elog})]. There are two ways of minimizing the total energy ${\cal E}_M(L,\delta)-\mu_0M_sd\,H\,\delta$, with $M_s\doteq M_0m_s$ the domain magnetization. The first one minimizes the total energy at fixed period $2L$, i.e.\ the number of stripes per unit length is conserved and only $\delta$ is allowed to vary, in the range $|\delta|<1$. At fixed period, the minimum is at $\tan(\pi\delta/2)=H/H^*$, $H^*\doteq M_sd/(2L)$, so that
\begin{equation}
\frac{M(H)}{M_s}=\frac2\pi\arctan\frac{H}{H^*}
\label{eq:arctan}
\end{equation}
This solution corresponds to the green solid curve in Fig.~\ref{fig:mH}(a). In full equilibrium the total energy is minimized with respect to both variables, $\delta$ and $L$. For sharp walls this was done in Ref.~\onlinecite{Saratz}, with the result $L(H)=L_0/\sqrt{1-H^2/H_C^2}$ [Fig.~\ref{fig:mH}(b)], with $H_C=M_sd/(2L_0)$ equal to $H^*$ at the zero-field period $L_0$, and 
\begin{equation}
\frac{M(H)}{M_s}=\frac2\pi\arcsin\frac{H}{H_C}
\label{eq:arcsin}
\end{equation}
This solution corresponds to the blue solid curve in Fig.~\ref{fig:mH}(a). In Eq.~(\ref{eq:arcsin}) the film saturates at $H_C$, which it reaches with a vertical tangent, while Eq.~(\ref{eq:arctan}) approaches saturation only asymptotically. Both curves have the
same initial slope, Eq.~(\ref{eq:law}) with $L=L_0$ [shaded interval in Fig.~\ref{fig:mH}(a)].\\ Both curves are equilibrium curves, but under different constraints. The 
difference is topological: a larger period requires fewer stripes, and
minority stripes can disappear only through the motion of topological
defects, i.e.\ retracting stripe ends and gliding or climbing dislocations.
Wall displacement is local and fast; a change of the period is collective,
slow, typically thermally activated and hindered by pinning.\cite{Venus,SaratzPRB} A
measurement that is fast compared with the motion of the defects, or a
pattern whose domain number is frozen, follows
Eq.~(\ref{eq:arctan}); a measurement slow enough for the stripe density to
adapt follows Eq.~(\ref{eq:arcsin}), up to the transition to a bubble
lattice.\cite{Saratz} Intermediate cases give a response that depends on
frequency or sweep rate. The standard proposed in this Letter assumes a
frozen domain number, i.e.\ Eq.~(\ref{eq:arctan}), and the experiments presented in Fig.~\ref{fig:MH} indeed display a non-linearity of the type of Eq.~(\ref{eq:arctan}).

Table~\ref{tab:values} lists values for the stripe widths
observed in Fe/Cu(001). The susceptibility exceeds that of the Pt standard by
six to nine orders of magnitude; the moment per unit field for $L=1\,\mu$m is
that of about half a gram of Pd.\cite{CRC} The price is the small field
scale $H^*$.
\begin{table}[hbt!]
\caption{Susceptibility, field scale and moment per unit field for $d=0.36$\,nm
and, for $H^*$, $\mu_0M_s=2$\,T; $\partial\mathcal M/\partial H$ for $A=25$\,mm$^2$ is
independent of $d$ (1\,m$^3$ $=7.96\times10^4$\,emu/Oe).}
\label{tab:values}
\begin{ruledtabular}
\begin{tabular}{llll}
$L$ & $\chi$ & $\mu_0H^*$ & $\partial\mathcal M/\partial H$ (m$^3$)\\
\hline
$0.1\,\mu$m & $3.5\times10^2$ & $3.6$\,mT & $3.2\times10^{-12}$\\
$1\,\mu$m & $3.5\times10^3$ & $0.36$\,mT & $3.2\times10^{-11}$\\
$10\,\mu$m & $3.5\times10^4$ & $36\,\mu$T & $3.2\times10^{-10}$\\
$64\,\mu$m & $2.3\times10^5$ & $5.6\,\mu$T & $2.0\times10^{-9}$\\
\end{tabular}
\end{ruledtabular}
\end{table}
The magnitude of $\chi$ follows from the equilibrium stripe width of an
ultrathin film, which can be much larger than the film thickness.\cite{SaratzPRB}

Stripe domains contain some amount of disorder.\cite{SaratzPRB,Portmann}
In the first place, the temperature reduces the
magnetization within the domains and $m_s$ becomes temperature dependent.
However, as long as the domains are ``well formed'', $m_s$
cancels between the stiffness, $\propto m_s^2$, and the
Zeeman energy, $\propto m_s$, once the response is expressed through
$M=M_0m_s\delta$. Remarkably, at the (mean-field) Curie temperature, a mean-field
approach predicts a perfectly \textbf{sinusoidal} profile and $\chi(T_c)=\frac4\pi
L_c/d$, with $L_c$ the stripe width at $T_c$: the same law as Eq.~(\ref{eq:law}), although the response at $T_c$ is carried entirely by the uniform component. Between these limits the total susceptibility dips below the law 
just below $T_c$. A standard must
therefore be used at temperatures well below $T_c$, where the domain
magnetization is saturated on the time scale of the measurement.\\
The stripes might also rotate or meander. The field couples to $M$, a scalar that
does not change when the stripes are rotated in the plane; regions of
different orientation respond alike, provided they are large (see next paragraph) compared with
$L$. The field couples only to the optical mode of the wall array, in which
neighbouring walls move in opposite directions, at zero wavevector along the
walls. Thermal meandering (and, potentially, the loss of positional order\cite{Kashuba}) is due to the
acoustic modes, which are soft, while the optical mode is gapped, so that meandering is not expected to change the response.\\
Dislocations and stripe-ends at mean spacing
$\ell\gg L$ change $\chi$ by the area fraction of their cores, of order
$(L/\ell)^2$. Dense labyrinth patterns, with defects at spacing $\sim L$, may change the prefactor $\frac4\pi$ and must be avoided.\\ 
Equation~(\ref{eq:law}) was obtained for a stripe structure repeating periodically, while practical samples have finite lateral size. With the Amperian-current model [SM, Sec.~\ref{SM-sec:finite}] we show that $81\%$ of the stiffness is provided by the nearest-neighbour walls and $96\%$ by about 20 stripes [SM, Eq.~(\ref{SM-eq:FM})].

Besides providing a standard, a second possible application is magnetic field amplification. Near a wall the stray field depends strongly on the wall position. A probe at height $z$ above a wall, with $d,t\ll z\ll L$, sees the field of the Amperian line current $I=2M_sd$ carried by the wall
(SM, Sec.~\ref{SM-sec:finite}), whose
perpendicular component changes with the wall position $u$ as $\mu_0Iu/(2\pi
z^2)$. With the displacement $u=\frac2\pi L^2H/(M_sd)$ of the walls in a
uniform field, the perpendicular component of $B$ changes by 
$\frac{2}{\pi^2}(L/z)^2\mu_0H$.
For $L=10\,\mu$m and $z=50$\,nm, as for a nitrogen-vacancy centre close to
the surface,\cite{NV} the local field change is about $8000$ times the applied field.

In summary, a film with a stable stripe pattern, e.g., protected by a capping layer, with a fixed number of domains and reversibly moving walls, has the moment per unit field $\frac4\pi A\langle L\rangle$, with $\langle L\rangle$ the
area-weighted average stripe width. The root of this simple law is a mathematical identity, Parseval's relation. The value is traceable to two length
measurements: the film area and the stripe width, e.g., from the peak position 
of the structure factor measured by resonant x-ray diffraction through the cap.\cite{Lov} Compared with the Pt standard it has a thin-film geometry and a much larger susceptibility. The accuracy of the standard is that of $\langle L\rangle$, together with the conditions: reversible wall motion at the measuring time scale, a fixed
number of domains in the fields used, temperatures well below $T_c$,
$d\ll t\ll L$ and stripes that are locally parallel over a few periods.
The stiffness is obtained at fixed $L$, without using the condition that $L$ minimizes the free energy. The law therefore holds for the actual stripe width of the pattern, whether or not it is the equilibrium width; $\chi$ and $L$ must be determined on the same pattern.

\section*{Supplementary Material}
See the supplementary material for the Abel and Boole summation formulas
(Sec.~\ref{SM-sec:AbelBoole}), the Fourier coefficients of the profile and
the wall form factor (Sec.~\ref{SM-sec:Fourier}), a second proof of the
sum rule (Sec.~\ref{SM-sec:sumrule2}), the derivation of the
magnetostatic energy and of the susceptibility, including the exact result
for sharp walls of any thickness (Sec.~\ref{SM-sec:slab}), the energy for
arbitrary wall displacement (Sec.~\ref{SM-sec:anydelta}), an estimate of
finite-size effects (Sec.~\ref{SM-sec:finite}) and the analysis of the
magnetization curves of Fig.~\ref{fig:MH} (Sec.~\ref{SM-sec:fit}).

\section*{Author Declarations}
\subsection*{Conflict of Interest}
The authors have no conflicts to disclose.

\subsection*{Author Contributions}
\textbf{D. Pescia:} Conceptualization; Formal analysis; Writing -- original
draft; Writing -- review \& editing.\\
\textbf{N. Saratz, U. Ramsperger:} Experiments; Writing -- review \& editing.

\section*{Data Availability}
The data that support the findings of this study are available within the
article and its supplementary material. Some of the Fe/Cu(001) data appear in 
Ref.~\onlinecite{SaratzNC}.

\input{supplement}

\end{document}

%% file: supplement.tex
\clearpage
\onecolumngrid
\setcounter{equation}{0}
\setcounter{figure}{0}
\setcounter{table}{0}
\setcounter{section}{0}
\renewcommand{\theequation}{S\arabic{equation}}
\renewcommand{\thesection}{S\arabic{section}}
\renewcommand{\thetable}{S\Roman{table}}
\renewcommand{\thefigure}{S\arabic{figure}}
\renewcommand{\theHequation}{S\arabic{equation}}
\renewcommand{\theHsection}{S\arabic{section}}
\renewcommand{\theHtable}{S\arabic{table}}
\renewcommand{\theHfigure}{S\arabic{figure}}
\renewcommand{\citenumfont}[1]{S#1}
\renewcommand{\bibnumfmt}[1]{\textsuperscript{S#1}}

\begin{center}
{\large\bfseries Supplementary Material:\\ A magnetic moment standard based on lengths}\\[2ex]
D. Pescia, N. Saratz, and U. Ramsperger\\[0.5ex]
{\itshape Laboratory for Solid State Physics, ETH Zurich, 8093 Zurich, Switzerland}
\end{center}

Equation, section and figure numbers with the prefix S refer to this
Supplementary Material; those without it refer to the main text. Notation
as in the main text: $m(x)$ is the $z$ component of the magnetization in
units of $M_0$, $m_s$ its value inside the domains, $M_s\doteq M_0m_s$ the
domain magnetization, $2L$ the period, $k\doteq\pi/L$, $k_n\doteq nk$, $t$
the wall width (Sec.~\ref{SM-sec:Fourier}), $d$ the film thickness, and $M\doteq M_0m_s\delta$ the
average magnetization produced by the wall displacement.

\section{Abel and Boole summation formulas}
\label{SM-sec:AbelBoole}
The derivation uses two tools for alternating series, which we recall here.

\paragraph{Abel summation.} Abel's method assigns a value to the
non-convergent sums $\sum_{n\ge1}(-1)^nn^j$ [Ref.~\onlinecite{SM-Hardy}, \S1.3(2), Eq.~(1.3.2), p.~7; the values below are derived in \S1.2(2), Eqs.~(1.2.7), (1.2.12), (1.2.13) and (1.2.17), pp.~2--3, and proved to be Abel sums in \S2.3, Eqs.~(2.3.3)--(2.3.7), p.~24; note that Hardy writes $(-1)^{n-1}$]:
\begin{equation}
\sum_{n\ge1}(-1)^nn^j\doteq\lim_{z\to1^-}\sum_{n\ge1}(-1)^nn^jz^n=-\eta(-j),
\end{equation}
with $\eta$ the Dirichlet eta function, so that
\begin{equation}
\sum_{n\ge1}(-1)^n=-\tfrac12,\quad\sum_{n\ge1}(-1)^nn=-\tfrac14,\quad
\sum_{n\ge1}(-1)^nn^2=0,\quad\sum_{n\ge1}(-1)^nn^3=\tfrac18,\quad
\sum_{n\ge1}(-1)^nn^4=0 .
\label{SM-eq:abel}
\end{equation}

\paragraph{Boole summation.} If a smooth function $\varphi(x)$ and its derivatives vanish for $x\rightarrow \infty$, Boole's formula,\cite{SM-Boole,SM-Borwein} 
reads, with the Bernoulli numbers $B_{2m}$ ($B_2=\frac16$, $B_4=-\frac1{30}$, $B_6=\frac1{42}$, \dots),
\begin{equation}
\sum_{n\ge1}(-1)^n\varphi(n)=-\frac{\varphi(0)}2+\sum_{m\ge1}c_m\,\varphi^{(2m-1)}(0),\qquad
c_m=-\frac{(2^{2m}-1)\,B_{2m}}{(2m)!},
\label{SM-eq:boolecm}
\end{equation}
so that $c_1=-\frac14$, $c_2=\frac1{48}$, $c_3=-\frac1{480}$. Explicitly,
\begin{equation}
\sum_{n\ge1}(-1)^n\varphi(n)=-\frac{\varphi(0)}2-\frac{\varphi'(0)}4
+\frac{\varphi'''(0)}{48}-\frac{\varphi^{(5)}(0)}{480}+\dots .
\label{SM-eq:boole}
\end{equation}
For $\varphi(n)=n^j$ Boole's formula reproduces the Abel values,
Eq.~(\ref{SM-eq:abel}): Boole's formula is Abel summation extended to
functions.

\paragraph{Asymptotic character of Boole's formula.} The right-hand side
of Eq.~(\ref{SM-eq:boolecm}) is in general an asymptotic, not a convergent,
expansion. Two facts are involved.

\textit{(i) For a fixed function the series usually diverges.} Since
$|B_{2m}|\simeq2\,(2m)!/(2\pi)^{2m}$ for large $m$, the coefficients
decrease only geometrically, $|c_m|\simeq2/\pi^{2m}$. For a generic smooth function, however, the derivatives grow factorially (e.g.\ $\varphi^{(k)}(0)=(-1)^kk!$ for $\varphi(x)=1/(1+x)$), the
terms $c_m\varphi^{(2m-1)}(0)$ eventually increase without bound, and the
series diverges.

\textit{(ii) For a slowly varying function the truncated series is accurate.} For $\varphi(x)=F(\varepsilon x)$, each derivative carries a factor $\varepsilon$, $\varphi^{(2m-1)}(0)=\varepsilon^{2m-1}F^{(2m-1)}(0)$,
and Eq.~(\ref{SM-eq:boolecm}) becomes a series in odd powers of $\varepsilon$.
It may still diverge for every fixed $\varepsilon>0$, but its truncation
after $M$ terms has an error of higher order:
\begin{equation}
\sum_{n\ge1}(-1)^nF(\varepsilon n)=-\frac{F(0)}2+\sum_{m=1}^{M}c_m\,\varepsilon^{2m-1}F^{(2m-1)}(0)+R_M(\varepsilon),\qquad
|R_M(\varepsilon)|\le C_M\,\varepsilon^{2M+1},
\label{SM-eq:booleR}
\end{equation}
with $C_M$ independent of $\varepsilon$.

\textit{Convergent versus asymptotic.} A convergent series is used at fixed
$\varepsilon$ with $M\to\infty$, and the error tends to zero; this fails
here because the derivatives grow too fast. An asymptotic expansion is used
at fixed $M$ with $\varepsilon\to0$, and the error vanishes as
$\varepsilon^{2M+1}$: a few terms are very accurate for slowly varying
functions, although adding too many terms eventually makes the
approximation worse.

\section{Fourier coefficients}
\label{SM-sec:Fourier}
The sharp profile, with minority stripes of width $L(1-\delta)$ and majority
stripes of width $L(1+\delta)$ [Fig.~\ref{fig:stripes}(b) of the main text, dotted], has
the Fourier coefficients
\begin{equation}
a_0=m_s\delta,\qquad a_n^{\rm sharp}=-\frac{4m_s}{n\pi}\sin\frac{n\pi(1-\delta)}{2}.
\label{SM-eq:sharp}
\end{equation}
Walls of finite width are obtained by convolving the sharp profile with an
even kernel $K_t(x)=K_t(-x)$, normalized to $\int K_t\,dx=1$. As the kernel
has the characteristic length $t$, we write it as $K_t(x)=K(x/t)/t$. For a
kernel of compact support, $t$ is the full width of the wall: $K_t$ vanishes
for $|x|>t/2$, i.e.\ $K(s)=0$ for $|s|>\frac12$, so that the convolved profile
differs from $\pm m_s$ only within $t/2$ of each sharp wall, and neighbouring
walls do not overlap as long as $t\le L(1-|\delta|)$. Since a
convolution in real space is a product in Fourier space,
$a_n=a_n^{\rm sharp}g_n$, with the form factor of the walls
\begin{equation}
g_n\doteq\int dx\,K_t(x)\cos k_nx=\int ds\,K(s)\cos(\varepsilon ns),\qquad
\varepsilon\doteq kt=\frac{\pi t}{L},
\label{SM-eq:formfactor}
\end{equation}
where the substitution $x=ts$ was used, and $g_0=1$. Thus $g_n$ depends on
$n$ and $t$ only through $\varepsilon n$, and we write
$g_n^2\doteq F(\varepsilon n)$, with $F$ even and $F(0)=1$. For the box
kernel, $K_t=1/t$ for $|x|<t/2$, $F(u)=[\sin(u/2)/(u/2)]^2$ and
$F''(0)=-\frac16$; for a wall with the profile $\tanh(x/t)$, i.e.\
$K_t(x)=\frac1{2t}\,{\rm sech}^2(x/t)$, $t$ is a decay length rather than a
full width (the wall has exponential tails and never reaches $\pm m_s$
exactly); then $F(u)=[(\pi u/2)/\sinh(\pi u/2)]^2$ and $F''(0)=-\frac{\pi^2}6$.

\section{Second proof of the sum rule: Boole summation}
\label{SM-sec:sumrule2}
The main text proves the sum rule, Eq.~(\ref{eq:sumrule}), with
Parseval's theorem in real space. Here we evaluate the sum directly with
Boole's formula.

We apply Eq.~(\ref{SM-eq:boole}) to
$\varphi(n)=F(\varepsilon n)$. Then $\varphi(0)=F(0)=1$ and
$\varphi^{(j)}(0)=\varepsilon^jF^{(j)}(0)$. $F$ is even, so all its odd
derivatives vanish at the origin, and only the odd derivatives enter
Eq.~(\ref{SM-eq:boole}) after its first term. Hence
\begin{equation}
1+2\sum_{n\ge1}(-1)^nF(\varepsilon n)=1+2\Big[-\frac12+0\cdot\varepsilon+0\cdot\varepsilon^3+0\cdot\varepsilon^5+\dots\Big]=0+0\cdot\varepsilon+0\cdot\varepsilon^3+\dots,
\label{SM-eq:boolesum}
\end{equation}
i.e.\ the sum rule, Eq.~(\ref{eq:sumrule}), holds to all orders in $\varepsilon=\pi t/L$, for any
kernel. For sharp walls, $\varepsilon=0$, Eq.~(\ref{SM-eq:boolesum}) reduces to
the Abel value $\sum_{n\ge1}(-1)^n=-\frac12$, Eq.~(\ref{SM-eq:abel}).

\textbf{Remark.} As pointed out in Ref.~\onlinecite{SM-Hardy} (\S2.5, p.~28), an asymptotic series such as the right-hand side of Eq.~(\ref{SM-eq:boolesum}) cannot detect contributions that vanish faster than any power of $\varepsilon$, such as $e^{-2L/t}$. Indeed, for a kernel with exponential tails, such as the $\tanh(x/t)$ wall, Poisson's summation formula\cite{SM-Poisson} gives
\begin{equation}
1+2\sum_{n\ge1}(-1)^nF(\varepsilon n)\simeq16\Big(\frac Lt\Big)^2e^{-2L/t},
\label{SM-eq:tanhviol}
\end{equation}
a violation beyond all orders in $t/L$, invisible to
Eq.~(\ref{SM-eq:boolesum}). Numerical direct summation shows that, in the regime $t\ll L$, this violation is negligible compared with the correction $\frac14\varepsilon^2F''(0)$ in Eq.~(\ref{eq:result}) of the main text.

\section{The slab magnetostatic energy}
\label{SM-sec:slab}
\subsection{The exact expression}
For a slab of thickness $d$ with perpendicular magnetization
$M_0m(\vec\rho)$, uniform across the thickness, the magnetostatic energy
is\cite{SM-Garel,SM-Saratz,SM-SaratzPRB}
\begin{equation}
E_M=\frac{\mu_0}{8\pi^2}\,d\,M_0^2\int d^2\rho\int d^2\rho'\,
m(\vec\rho)\,m(\vec\rho')\int d^2q\,e^{i\vec q\cdot(\vec\rho-\vec\rho')}\,
\frac{1-e^{-qd}}{qd}.
\label{SM-eq:A34}
\end{equation}
For a periodic profile, $m(\vec\rho)=\sum_nm_ne^{i\vec k_n\cdot\vec\rho}$,
the integrals over $\vec\rho$ and $\vec\rho'$ give
$(2\pi)^2\delta(\vec q+\vec k_n)$ and $(2\pi)^2\delta(\vec q-\vec k_{n'})$;
the integral over $\vec q$ then gives
$(2\pi)^4\delta(\vec k_n+\vec k_{n'})$, and $(2\pi)^2\delta(0)=A$, the area
of the sample. Hence the energy per unit area is
\begin{equation}
{\cal E}_M\doteq\frac{E_M}{A}=\frac{\mu_0M_0^2d}{2}\sum_n|m_n|^2f(k_nd),\qquad
f(k_nd)=\frac{1-e^{-k_nd}}{k_nd},\quad f(0)=1 .
\end{equation}
Fourier components with different wave vectors do not couple, and
$f(k_nd)$ acts as the demagnetizing factor of the component with wave vector
$k_n$. For the profiles
\begin{equation}
m(x)=a_0+\sum_{n\ge1}a_n\cos k_nx,
\end{equation}
$m_0=a_0$ and $m_{\pm k_n}=a_n/2$, so that
\begin{equation}
{\cal E}_M=\frac{\mu_0M_0^2d}{2}\Big[a_0^2+\frac12\sum_{n\ge1}a_n^2\,f(k_nd)\Big].
\label{SM-eq:A3}
\end{equation}
With the coefficients of Sec.~\ref{SM-sec:Fourier},
\begin{equation}
{\cal E}_M(\delta)=\frac{\mu_0M_s^2d}{2}\Big[\delta^2+\frac8{\pi^2}
\sum_{n\ge1}\frac{F(\varepsilon n)\,f(nkd)}{n^2}\sin^2\Big(\frac{n\pi}{2}(1-\delta)\Big)\Big],
\label{SM-eq:EMdelta}
\end{equation}
exact for any $\delta$ for which the walls do not overlap, i.e.\
$t\le L(1-|\delta|)$ for a kernel vanishing for $|x|>t/2$ (for sharp walls,
for all $|\delta|<1$).

\subsection{Expansion in $\delta$}
With $\sin^2(\frac{n\pi}2-\frac{n\pi\delta}2)=\frac12[1-(-1)^n\cos n\pi\delta]$,
Eq.~(\ref{SM-eq:EMdelta}) becomes
\begin{equation}
{\cal E}_M(\delta)=\frac{\mu_0M_s^2d}{2}\Big[\delta^2+\frac4{\pi^2}
\sum_{n\ge1}\frac{F(\varepsilon n)\,f(nkd)}{n^2}\big(1-(-1)^n\cos n\pi\delta\big)\Big].
\label{SM-eq:EMdeltab}
\end{equation}
Using
\begin{equation}
1-(-1)^n\cos n\pi\delta=\big[1-(-1)^n\big]+(-1)^n\,\frac{n^2\pi^2}2\,\delta^2+O(\delta^4)
\end{equation}
we obtain, ordering by powers of $\delta$:
\begin{itemize}
\item \textit{Order $\delta^0$.} The bracket $[1-(-1)^n]$ keeps only odd $n$
and gives the constant
\begin{equation}
{\cal E}_M(0)=\frac{\mu_0M_s^2d}{2}\cdot\frac8{\pi^2}\sum_{n\ {\rm odd}}
\frac{F(\varepsilon n)\,f(nkd)}{n^2}.
\label{SM-eq:E0}
\end{equation}
It does not depend on $\delta$ and does not enter the response to the
applied field; it fixes the period through its dependence on $L$. For sharp
walls it is
$\frac12\mu_0M_s^2d-\frac{\mu_0M_s^2d^2}{\pi L}\big[\ln\frac{2L}{\pi d}+\frac32\big]
+O(d^4/L^3)$.\cite{SM-Saratz}
\item \textit{Order $\delta$.} The magnetostatic energy is even in $\delta$;
there is no linear term.
\item \textit{Order $\delta^2$.} From the term $\delta^2$ of
Eq.~(\ref{SM-eq:EMdeltab}) and from the cosine, where the factor $n^2$ cancels
the $1/n^2$,
\begin{equation}
{\cal E}_M\big|_{\delta^2}=\frac{\mu_0M_s^2d}{2}\,\delta^2\Big[1+2\sum_{n\ge1}(-1)^nF(\varepsilon n)f(nkd)\Big]
=\frac{\mu_0d}{2}\Big[1+2\sum_{n\ge1}(-1)^nF(\varepsilon n)f(nkd)\Big]M^2 .
\label{SM-eq:stif}
\end{equation}
With the Zeeman energy $-\mu_0dHM$, the minimum is at $M=\chi H$, with the
exact susceptibility
\begin{equation}
\frac1\chi=1+2\sum_{n\ge1}(-1)^nF(\varepsilon n)f(nkd).
\label{SM-eq:central}
\end{equation}
\end{itemize}

\subsection{Walls of finite width, ultrathin limit}
\label{SM-sec:thin}
The ultrathin limit retains the two lowest terms of the Taylor expansion of
the form factor, $f(nkd)=1-\frac{nkd}{2}+\dots$, which gives Eq.~(\ref{eq:thin}) of the
main text,
\begin{equation}
\frac1\chi=\Big[1+2\sum_{n\ge1}(-1)^nF(\varepsilon n)\Big]
-k\,d\,\sum_{n\ge1}(-1)^nn\,F(\varepsilon n) .
\label{SM-eq:thin}
\end{equation}
The sum rule, Eq.~(\ref{eq:sumrule}) of the main text, cancels the square bracket, leaving
$1/\chi=-kd\sum_{n\ge1}(-1)^nn\,F(\varepsilon n)$. For sharp walls, $F=1$,
the Abel value $\sum_n(-1)^nn=-\frac14$ gives $1/\chi=kd/4$, i.e.\
$\chi=4/(kd)=\frac4\pi\frac Ld$. For walls of finite width, Boole's formula,
Eq.~(\ref{SM-eq:boole}), with $\varphi(n)=nF(\varepsilon n)$, $\varphi'(0)=1$
and $\varphi'''(0)=3\varepsilon^2F''(0)$, gives
\begin{equation}
\sum_{n\ge1}(-1)^nn\,F(\varepsilon n)=-\frac14+\frac{\varepsilon^2}{16}F''(0)+O(\varepsilon^4)
\end{equation}
and, accordingly,
\begin{equation}
\chi=\frac{4}{\pi}\,\frac{L}{d}\Big[1+\frac{\varepsilon^2}{4}F''(0)+O(\varepsilon^4)\Big].
\end{equation}
The correction is negative because $F$ is largest at $u=0$:
$-\pi^2t^2/(24L^2)$ for the box kernel and $-\pi^4t^2/(24L^2)$ for
$\tanh(x/t)$ walls.

\subsection{Walls of finite width, beyond the ultrathin limit}
\label{SM-sec:beyond}
The next terms of the expansion of $f(nkd)$ are
$+\frac{(nkd)^2}{6}-\frac{(nkd)^3}{24}$, so that
\begin{equation}
\frac1\chi=-kd\sum_{n\ge1}(-1)^nnF(\varepsilon n)+\frac{(kd)^2}3\sum_{n\ge1}(-1)^nn^2F(\varepsilon n)-\frac{(kd)^3}{12}\sum_{n\ge1}(-1)^nn^3F(\varepsilon n)+\dots
\end{equation}
Boole's formula applied to $n^jF(\varepsilon n)$ gives
$\sum_n(-1)^nn^2F(\varepsilon n)=0$, since $n^2F(\varepsilon n)$ is even
and vanishes at $n=0$, and
\begin{equation}
\sum_{n\ge1}(-1)^nn^3F(\varepsilon n)=\frac18-\frac{\varepsilon^2}8F''(0)+\dots
\end{equation}
This leads to Eq.~(\ref{eq:result}) of the main text,
\begin{equation}
\chi=\frac{4}{\pi}\,\frac{L}{d}\Big[1+\frac{\varepsilon^2}{4}F''(0)
+\frac{\pi^2}{24}\,\frac{d^2}{L^2}+\dots\Big].
\label{SM-eq:result}
\end{equation}

\subsection{Sharp walls, exact $\chi$ for any thickness}
\label{SM-sec:sharpexact}
\begin{figure}[t]
\includegraphics[width=8cm]{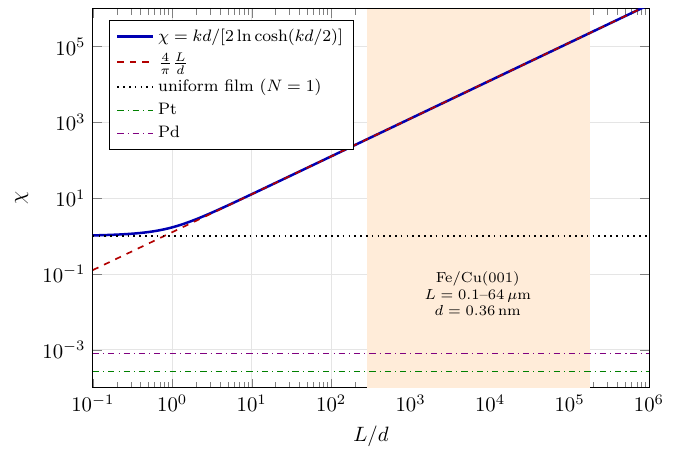}
\caption{Susceptibility of a stripe array with sharp walls and rigid
perpendicular magnetization versus $L/d$, Eq.~(\ref{SM-eq:chisharp}) (solid),
its ultrathin limit $\frac4\pi\frac Ld$ (dashed) and the demagnetizing limit
$\chi=1$ (dotted). Shaded: stripe widths observed in Fe/Cu(001),
$L=0.1$--$64\,\mu$m, for $d=0.36$\,nm. Dash-dotted: volume susceptibilities
of Pt (SRM 764a) and Pd at 298\,K.\cite{SM-SRM764a,SM-CRC}}
\label{SM-fig:chi}
\end{figure}

For sharp walls, $F=1$, Eq.~(\ref{SM-eq:central}) can be summed exactly for
any $kd$, i.e.\ beyond the ultrathin limit:
\begin{equation}
\sum_{n\ge1}(-1)^nf(nkd)=\frac1{kd}\Big[\sum_{n\ge1}\frac{(-1)^n}n
-\sum_{n\ge1}\frac{(-1)^ne^{-nkd}}n\Big]=\frac1{kd}\Big[-\ln2+\ln\big(1+e^{-kd}\big)\Big].
\end{equation}
Both series converge (the first conditionally). Then, with
$\ln\frac{1+e^{-kd}}2=\ln\cosh\frac{kd}{2}-\frac{kd}{2}$,
\begin{equation}
\frac1\chi=1+\frac{2}{kd}\ln\frac{1+e^{-kd}}2=\frac{2}{kd}\ln\cosh\frac {kd}{2},\qquad
\chi^{\rm sharp}=\frac{kd}{2\ln\cosh(kd/2)} .
\label{SM-eq:chisharp}
\end{equation}
With $\ln\cosh y=\frac{y^2}2-\frac{y^4}{12}+\frac{y^6}{45}-\dots$, for small
$kd$,
\begin{equation}
\chi^{\rm sharp}=\frac4\pi\,\frac Ld\Big[1+\frac{(kd)^2}{24}-\frac{(kd)^4}{960}+\dots\Big].
\label{SM-eq:chisharpseries}
\end{equation}
Equation~(\ref{SM-eq:chisharpseries}) takes the form factor $f$ into account
exactly and expands the final susceptibility for small $kd$;
Eq.~(\ref{SM-eq:result}), instead, expands $f$ for small $kd$ and sums the
series with Boole's formula. The two approaches give the same correction of
order $(kd)^2=\pi^2d^2/L^2$. In the opposite limit, $kd\gg1$,
Eq.~(\ref{SM-eq:chisharp}) gives $\chi\to1+2\ln2/(kd)$ (Fig.~\ref{SM-fig:chi}):
the harmonics no longer cancel the ``1'' in the square bracket of
Eq.~(\ref{SM-eq:stif}), and the stiffness against wall displacements is that of
the uniform magnetization component. The value $\chi=1$ is indeed that of a
film without domains in a perpendicular field, whose energy per unit volume,
$\frac12\mu_0M^2-\mu_0HM$, is minimal at $M=H$.

\section{Sharp walls, any $\delta$, ultrathin limit}
\label{SM-sec:anydelta}
We now set $F(\varepsilon n)=1$ and $f(nkd)=1-\frac{nkd}{2}$ in
Eq.~(\ref{SM-eq:EMdeltab}), but keep the exact $\delta$ dependence
$1-(-1)^n\cos n\pi\delta$. ${\cal E}_M$ then has two components,
\begin{equation}
\frac{\mu_0M_s^2d}{2}\Big[\delta^2+\frac4{\pi^2}
\sum_{n\ge1}\frac{1-(-1)^n\cos n\pi\delta}{n^2}\Big]
\end{equation}
and
\begin{equation}
-\frac{\mu_0M_s^2d}{2}\,\frac4{\pi^2}\,\frac{kd}{2}\sum_{n\ge1}\frac{1-(-1)^n\cos n\pi\delta}{n}.
\end{equation}
The first is evaluated with the Fourier series
$\sum_{n\ge1}(-1)^n\cos(n\theta)/n^2=-\frac{\pi^2}{12}+\frac{\theta^2}4$,
$|\theta|\le\pi$, and $\sum_{n\ge1}1/n^2=\frac{\pi^2}6$:
\begin{equation}
\frac{\mu_0M_s^2d}{2}\Big[\delta^2+\frac4{\pi^2}\Big(\frac{\pi^2}6+\frac{\pi^2}{12}-\frac{\pi^2\delta^2}4\Big)\Big]=\frac{\mu_0M_s^2d}{2} .
\end{equation}
The $\delta^2$ of the uniform component is cancelled by the harmonics for
\emph{every} $\delta$, not only to second order: this is Parseval's
relation for the square wave, $\langle m^2\rangle=m_s^2$, i.e.\ the sum rule,
Eq.~(\ref{eq:sumrule}) of the main text, at all orders. In the second component the series
$\sum1/n$ diverges, but it does not depend on $\delta$ (with the exact $f$
it produces the logarithm in ${\cal E}_M(0)$, Eq.~(\ref{SM-eq:E0})). The
$\delta$-dependent part, measured from $\delta=0$, converges:
\begin{equation}
\sum_{n\ge1}\frac{(-1)^n\big(\cos n\pi\delta-1\big)}{n}= -\ln\cos\frac{\pi\delta}2 ,\qquad |\delta|<1,
\end{equation}
which follows from $\sum_{n\ge1}(-1)^n\cos(n\theta)/n=-\ln\big(2\cos\frac\theta2\big)$
and $\sum_{n\ge1}(-1)^n/n=-\ln2$. With the prefactor
$\frac{\mu_0M_s^2d}{2}\,\frac4{\pi^2}\,\frac{kd}{2}=\frac{\mu_0M_s^2d^2}{\pi L}$
and the Zeeman energy, the total energy per unit area is
\begin{equation}
{\cal E}(\delta)=\text{const}-\frac{\mu_0M_s^2d^2}{\pi L}\,
\ln\cos\frac{\pi\delta}2-\mu_0M_sd\,H\,\delta
\label{SM-eq:Elog}
\end{equation}
for any $|\delta|<1$. To second order in $\delta$,
$-\ln\cos(\pi\delta/2)\simeq\pi^2\delta^2/8$, it reproduces
$\chi=\frac4\pi\frac Ld$. We minimize ${\cal E}(\delta)$ at fixed $L$. Its
derivative, $\frac{\mu_0M_s^2d^2}{2L}\tan\frac{\pi\delta}2-\mu_0M_sdH$,
increases monotonically with $\delta$, so that ${\cal E}(\delta)$ is convex
and has a single minimum, at $\tan\frac{\pi\delta}2=H/H^*$,
$H^*=M_sd/(2L)$, i.e.\ $M=\frac2\pi M_s\arctan(H/H^*)$, Eq.~(\ref{eq:arctan}) of the main
text. Minimizing also with respect to $L$ gives the full-equilibrium curve,
Eq.~(\ref{eq:arcsin}) of the main text.\cite{SM-Saratz}

\section{Finite-size effects}
\label{SM-sec:finite}
How many stripes are required to obtain Eq.~(\ref{eq:law}) of the main text? To
estimate this, we compute the stiffness with the Amperian current model. At
a domain wall the change of magnetization produces the Amperian current
density $\nabla\times\vec M$. A sharp wall, across which $m$ changes by
$\pm2m_s$, carries the line current $I=2M_sd$ along the wall, with opposite
signs on neighbouring walls. At distances $s\gg d$ two such currents
interact through the two-dimensional, logarithmic potential: per unit wall
length, the interaction energy of two currents $I_i$ and $I_j$, $i\ne j$, at
distance $s_{ij}$ is $\frac{\mu_0}{2\pi}I_iI_j\ln(s_{ij}/\Lambda)$, with
$\Lambda$ an arbitrary reference length. The displacement $\delta$ shifts the
walls carrying $+I$ rigidly against those carrying $-I$. Distances between
walls of equal sign do not change; pairs of opposite sign are at distances
$mL\pm L\delta$, $m$ odd, so that
\begin{eqnarray}
{\cal E}(\delta)&=&\text{const}-\frac{\mu_0I^2}{4\pi\,L}\sum_{m\ \rm odd}\ln\big[(mL)^2-(L\delta)^2\big]\nonumber\\
&=&\text{const}+\frac{\mu_0I^2}{4\pi\,L}\,\delta^2\sum_{m\ \rm odd}\frac1{m^2}+O(\delta^4)\nonumber\\
&=&\text{const}+\frac\pi8\,\mu_0M_s^2\frac{d^2}{L}\,\delta^2 ,
\label{SM-eq:currents}
\end{eqnarray}
with $m=1,3,5,\dots$; this is the stiffness of Eq.~(\ref{SM-eq:Elog}). The
walls of opposite sign within the distance $(2M-1)L$ give the fraction
\begin{equation}
F_M=\frac{8}{\pi^2}\sum_{j=1}^M\frac{1}{(2j-1)^2}\simeq1-\frac{2}{\pi^2M}
\label{SM-eq:FM}
\end{equation}
of the stiffness: $0.81$ for the nearest neighbours, $0.96$ for $M=5$ (about
20 stripes) and $0.99$ for $M=20$ (about 80 stripes).

\section{Stripe width from the initial susceptibility}
\label{SM-sec:fit}
This section describes how the stripe widths shown in Fig.~\ref{fig:MH}(b)
of the main text were obtained from the MOKE magnetization curves of
Fig.~\ref{fig:MH}(a).

\paragraph{Initial susceptibility.} For each curve, $\chi_0$ is the slope of a
linear least-squares fit of $M(H)$ from $H=0$ up to the field $H_w$ at which
$M-M(0)$ has reached $30\%$ of its total increase $M_{\rm max}-M(0)$, with the
lower bound $H_w\ge3$\,Oe. All curves have such a linear range, followed by a
non-linear approach to saturation.

\paragraph{Conversion to a length.} With Eq.~(\ref{eq:law}) of the main
text, $L=(\pi/4)\,d\,(M_{\rm Fe,sat}/M_{\rm Kerr,sat})\,\chi_0$, where
$M_{\rm Fe,sat}/M_{\rm Kerr,sat}$ converts the Kerr signal into
magnetization, i.e.\ $L=K\chi_0$ with a single calibration factor $K$. $K$ is
fixed by a least-squares match, for $T\ge T^*$, to the stripe widths obtained
in Ref.~\onlinecite{SM-SaratzNC} (inset of Fig.~6g) at discrete bias fields
$B=0.49$--$6.02$\,Oe (mean over the five fields). The match uses all 214
temperatures common to both data sets between $T^*$ and $344.5$\,K, i.e.\
also curves of the same measurement above the range $T\le320$\,K shown in
Fig.~\ref{fig:MH}; over these temperatures the two data sets agree
within $0.003\,\mu$m (rms). Restricting the match to the 119 temperatures
shown in Fig.~\ref{fig:MH}(b) gives the same $K$ to within $0.1\%$.

\paragraph{Omitted range.} Below $T^*$ the curves are remanent and strongly
non-linear, and their initial slope goes through a maximum at $282$\,K that
does not reflect the stripe width. This range is omitted from
Fig.~\ref{fig:MH}(b), which shows $\chi_0$ only for $T\ge T^*$.

\paragraph{2\,ML data.} The colored symbols are the stripe widths of a 2\,ML
film from Ref.~\onlinecite{SM-SaratzNC} (Fig.~6g), obtained from the MOKE
susceptibility and from SEMPA images, in heating and cooling. Each data set is
plotted against its own $T^*$ ($333$--$337$\,K), and only points with
$\tau\ge-0.0215$ are shown.